\documentclass[fleqn,10pt]{JLA_article} % Document font size and equations flushed left

\usepackage[english]{babel} % Specify a different language here - english by default

\usepackage{lipsum} % Required to insert dummy text. To be removed otherwise

\usepackage{hyperref} % Required for hyperlinks
\hypersetup{hidelinks,colorlinks,breaklinks=true,urlcolor=color2,citecolor=color1,linkcolor=color1,bookmarksopen=false,pdftitle={Title},pdfauthor={Author}}

\PaperTitle{Uncovering Collaborative Interaction Patterns in Multi-Actor Healthcare Simulation Using Heterogeneous Interaction Network Analysis} % Article title

\Authors{Hanyu Su\textsuperscript{1}, Huilin Zhang\textsuperscript{2}, Vanessa Echeverria\textsuperscript{3}, Roberto Martinez-Maldonado\textsuperscript{4}, Shihui Feng\textsuperscript{5}} 
\affiliation{\textsuperscript{1}\textit{Email: {\color{blue}suhanyu@connect.hku.hk} Address: Faculty of Education, The University of Hong Kong, Hong Kong, China. ORCID iD: \color{blue}{https://orcid.org/0009-0002-2947-6056}}}
\affiliation{\textsuperscript{2}\textit{Email: {\color{blue}huilinzhang@connect.hku.hk} Address: Faculty of Education, The University of Hong Kong, Hong Kong, China. ORCID iD:  \color{blue}{https://orcid.org/0009-0008-0120-3017}}} 
\affiliation{\textsuperscript{3}\textit{Email: {\color{blue}vanessa.echeverria@monash.edu} Address: Faculty of Information Technology, Monash University, Melbourne, Australia. ORCID iD: \color{blue}{https://orcid.org/0000-0002-2022-9588}}} % Author affiliation
\affiliation{\textit{Corresponding author} \textsuperscript{4}\textit{Email: {\color{blue}Roberto.MartinezMaldonado@monash.edu} Address: Faculty of Information Technology, Monash University, Melbourne, Australia. ORCID iD: \color{blue}{https://orcid.org/0000-0002-8375-1816}}}
\affiliation{\textit{Corresponding author} \textsuperscript{5}\textit{Email: {\color{blue}shihuife@hku.hk} Address: Faculty of Education, The University of Hong Kong, Hong Kong, China. ORCID iD: \color{blue}{https://orcid.org/0000-0002-5572-276X}}}

\Keywords{Heterogeneous Interaction Network Analysis, Interaction Targets, Interaction Profiles, Collaboration Analytics, Healthcare Simulation} 

\Submitted{xx/xx/xx}
\Accepted{xx/xx/xx}
\Published{xx/xx/xx}

\Volume{1}
\Number{1}
\Pages{1---10}
\Doi{xxx-xxx-xxx}
\Notesname{Notes for Practice} %If this is a Research Paper
\note{Considering learners' interaction targets is essential for understanding collaborative learning.}
\note{HINA offers a comprehensive framework and an effective tool for modelling and visualizing learners' collaborative interactions with different types of pedagogically designed actors.}

\note{Descriptively, learners in higher-performing groups showed more intensive, task-focused interactions and greater within-group coordination.}

\Abstract{Simulation-based learning enables learners to practice complex skills in authentic scenarios often involving multiple types of actors. Learners may communicate differently with each actor, reflecting distinct collaborative interaction patterns. Yet, previous research has often aggregated interactions across actors, overlooking how learners’ interaction patterns vary depending on which target they are interacting with. In this study, we addressed this gap by using Heterogeneous Interaction Network Analysis (HINA) to model whom learners engage with and how they communicate during a face-to-face collaborative healthcare simulation task. We analyzed automatically derived verbal-interaction data from 212 nursing students working in 53 groups, alongside educator-assessed group performance. Three interaction profiles were identified (i.e., \textit{Distributed}, \textit{Clinical-Focused}, and \textit{Narrowly Focused}). Profiles differed significantly in interaction quantity and diversity of interaction targets. The \textit{Clinical-Focused} profile showed the highest interaction quantity and the largest proportion of students in higher-performing groups, featuring peer coordination and doctor communication. The \textit{Narrowly Focused} profile involved fewer corresponding exchanges, while the \textit{Distributed} profile included more communication with the patient’s relative, which was peripheral to the key clinical demands. This study employs a novel method to uncover emergent collaborative interaction profiles, contributing a theoretical perspective on collaboration through the lens of heterogeneous interaction.}

\begin{document}

\flushbottom % Makes all text pages the same height

\maketitle % Print the title and abstract box

%\tableofcontents % Print the contents section

\thispagestyle{fancy} % Add header to first page

%----------------------------------------------------------------------------------------
%	ARTICLE CONTENTS
%----------------------------------------------------------------------------------------

\section{Introduction} % The \section*{} command stops section numbering

\addcontentsline{toc}{section}{Introduction} 

Situated learning plays an important role in helping learners develop knowledge and skills in contexts that reflect their real-world use \autocite{lave1991situated}. Simulation-based learning provides a pedagogical means of creating such situated learning experiences by engaging learners in authentic and immersive tasks \autocite{lateef2010simulation}. Beyond reproducing physical settings, face-to-face simulations also create dynamic and interactive environments in which learners must interpret unfolding situations and make decisions. These environments support the practice of complex skills and have therefore been widely adopted in professional education \autocite{chernikova2020simulation}. In healthcare education, simulation recreates clinical situations involving patients, peers, and other professionals, allowing learners to practice clinical, communication, and teamwork skills without risk to real patients \autocite{cant2010simulation, aebersold2018simulation}.

Many simulation environments include multiple embedded actors whose participation is designed to serve distinct pedagogical functions, such as providing information, challenging learners, or introducing competing situational demands \autocite{levin2026makes, koca2023influence}. For example, immersive healthcare simulations may include patient manikins (controlled by educators) who elicit patient-centered communication, healthcare professionals who create opportunities for interprofessional coordination, and simulated family members who introduce competing demands or deliberate distractions \autocite{nestel2014confederates, paguio2025functions}. The inclusion of these actors makes interaction part of the learning design, requiring learners to determine whom to engage, when, and for what purpose. Learners’ interactions are therefore distributed across actors---here referred to as interaction targets---as they exchange information, coordinate activities, and respond to emerging demands \autocite{battista2017activity}. These interactions can form distinct interaction profiles that reflect how learners organize collaboration, with potential implications for task performance.

Nevertheless, learners’ interactions with different types of actors have received limited attention in previous research on collaborative multi-actor simulation. Previous studies have often focused on learners’ overall engagement without distinguishing among the different types of interaction targets \autocite{reeve2025specialized, zhao2024epistemic, popov2025communication}. For example, \textcite{popov2025communication} coded team members’ speech acts during a simulation and then used ordered network analysis to capture communication patterns. However, their analysis did not capture the interactional structure of these communications, such as whom these communications were directed toward. However, similar forms of engagement may represent fundamentally different forms of collaborative patterns depending on the interaction target, with different implications for task performance. For example, asking group members questions helps clarify task responsibilities \autocite{woo2023navigating}, asking an expert questions helps learners obtain guidance \autocite{puustinen2009learning}, whereas questions that prolong task-irrelevant exchanges with embedded actors may divert attention from the primary task \autocite{vanderzwan2024don}. Yet, aggregating different interaction targets overlooks the granularity of learner engagement from the perspective of whom learners interact with and how their interactions differ across actors. This perspective is particularly important in multi-actor simulation tasks because whom learners interact with influences the information they can access, and how they interact determines whether this information can be effectively exchanged and incorporated into the group's work \autocite{faraj2000coordinating}. 

In this study, we collected automatically derived verbal-interaction data from 212 nursing learners working in 53 groups during a simulation embedded in an authentic undergraduate nursing course. Learners interacted with nurse peers, simulated patients, and educators portraying a doctor and a patient’s relative, each serving a distinct function within the learning design. This study aims to uncover and characterize emergent collaborative interaction profiles based on whom learners interact with and how their communication varies across actors. This analysis requires an approach capable of distinguishing among interaction targets and linking each target to the communicative behaviors occurring in those interactions. Heterogeneous Interaction Network Analysis (HINA) provides such an approach to model the interactions among multiple types of entities in learning processes \autocite{feng2026heterogeneous}. By modelling learner-interaction target relationships, HINA allows us to uncover the patterns of how learners engaged with different functionally differentiated actors. In addition, by modelling interaction target-communication relationships, we can further identify the communicative behaviors associated with particular interaction targets. This relational perspective provides a fine-grained account of collaborative interaction by capturing how learners’ engagement is organized across embedded actors and communicative functions. By further relating target-based interaction profiles to collaborative task performance, the study explores how the profiles relate to task performance. 

By bringing interaction targets into the analysis of collaborative processes, this study contributes to the understanding of collaborative learning in two ways. First, this study extends the perspective on collaboration by viewing it not as homogeneous dialogue within a group, but as interactions distributed across participants with distinct roles and functions, which is a characteristic of some realistic team-based learning situations. Second, the empirical findings offer implications for researchers and practitioners on how to assess and design collaborative simulation-based learning from the perspective of learners’ interactions with different actors.

%------------------------------------------------

\section{Literature Review}

\subsection{Simulation-Based Learning as Situated Practice}
Situated learning theory views learning as participation in concrete social practices situated within meaningful contexts \autocite{lave1991situated}. Since knowledge is inseparable from the activities and cultures in which it is used, learners must engage in authentic practices to understand how knowledge functions \autocite{brown1989situated}. Through participation in communities of practice, learners progress from peripheral positions toward fuller involvement by interacting with community members, tasks, and resources \autocite{brown1989situated,lave1991situated,o2020situated}.

Simulation-based learning provides designed and adjustable instructional conditions for such situated participation. Rather than reproducing reality entirely, simulations recreate and simplify key aspects of professional practice \autocite{chernikova2020simulation}. This allows learners to interact with real or virtual people, tools, and digital systems, and to shape the simulation's outcome through their decisions and actions \autocite{chernikova2020simulation,duchatelet2022assessment}. They may take the form of role-play, interactions with standardized (human) actors, high-fidelity mannequins, serious games, and immersive virtual reality environments \autocite{chernikova2020simulation}. Their educational value depends less on the perceived realism of the equipment and setting than on whether the simulated task is functionally aligned with its pedagogical purpose and the procedural and collaborative demands of actual practice  \autocite{hamstra2014reconsidering,sellberg2026simulation}. By controlling task complexity and event progression,  simulations can enable safe and repeated practice of rare, high-risk, or ethically constrained situations \autocite{duchatelet2022assessment,lehtinen2023can}. These learning opportunities are commonly organized through a briefing–scenario–debriefing cycle. \textit{Briefing} clarifies the learning objectives, roles, constraints, and performance expectations; the \textit{scenario} enables learners to act, exchange information, and receive support and feedback from instructors, systems, or peers in a dynamic situation; and \textit{debriefing} uses collective recall, discussion, and relevant materials to analyze specific actions and transform the simulated experience into understandings \autocite{sellberg2026simulation}.

Simulation-based learning has been widely adopted in higher education, with health professions education becoming a major area of application \autocite{chernikova2020simulation,motola2013simulation}. In this field, limited and uneven clinical exposure, patient-safety concerns, and the rarity of critical events constrain opportunities for direct practice \autocite{motola2013simulation}. Simulation therefore has been used to support the development and assessment of competencies required for safe and effective professional practice \autocite{cook2011technology}. Studies examining the outcomes of simulation-based learning in healthcare have investigated whether learners can translate what they acquire in simulated contexts into professional competence \autocite{cant2010simulation}. They have assessed outcomes such as knowledge, procedural skills, clinical reasoning, clinical judgment, and broader teamwork competence \autocite{hayden2014ncsbn,liaw2014comparison,yang2019improving}. Beyond these performance measures, self-efficacy, cognitive load, and learning satisfaction have been used to capture learners’ cognitive and affective responses to simulation experiences \autocite{roh2013effects,padilha2019clinical,chang2021effects}. The assessment of non-technical competencies presents a particular challenge: instruments used to evaluate communication, teamwork, leadership, situation awareness, and decision-making differ substantially in their content and psychometric support \autocite{gawronski2022instruments}. Outcome data can therefore indicate what learners achieve through simulation, but provide limited insight into how these outcomes emerge through their participation and interaction during the simulated activity.

To explain how learning outcomes emerge during simulation activities, learning-process data has been collected and analyzed. For example, video and audio recordings have been transcribed and coded to examine behaviors such as information provision, questioning, task allocation, and clinical reasoning. The distributions of these behaviors and their associations with performance may serve as evidence about information sharing and team coordination \autocite{hirokawa2012using,peng2019objective}. Discourse analysis pays closer attention to the contexts in which communication occurs and has been considered as evidence that can reveal how learners use language to negotiate roles, allocate tasks, respond to patients and make clinical decisions \autocite{atkins2016simulated,lunde2021exploring}. Network methods offer a relational and temporal view of simulation interactions. Social Network Analysis (SNA), which maps who communicates with whom, has been applied to examine the relative positions of different roles within a team \autocite{fornander2024team}. Epistemic Network Analysis (ENA) has been used to examine the relational structure among different communicative or knowledge-related behaviors \autocite{sullivan2018using}, whereas Ordered Network Analysis (ONA) has been applied to capture their sequence to reveal how teams process information and coordinate actions \autocite{zhao2026ordered}. In computer-based simulations, virtual patients, and serious games, system logs can be analyzed to identify events such as information access, action selection, decision-making, and time on task. Researchers have then used pathway-based metrics to evaluate diagnostic reasoning \autocite{furlan2022learning}, or sequence analysis and clustering to identify recurring action patterns and problem-solving strategies \autocite{novoseltseva2022examining}. Some studies have also integrated verbal, eye-tracking, and spatial-positioning data to examine the relationships among communication, attentional allocation, and embodied coordination \autocite{anbro2020using,feng2024heterogenous, zhao2022modelling}. From a situated learning perspective, these process data can reveal how learners participate in simulated practice through discursive negotiation, tool use, task-related action, and embodied coordination, thereby helping to explain how knowledge and competence develop as activities unfold. However, situated participation is also relational: it depends not only on what learners do but also on whom they interact with. Existing process analyses have generally not distinguished interactions by actor type, often combining interactions with different actors (such as patients, peers, professionals) within the same measures. This obscures how learners distribute their participation across functionally differentiated actors and navigate the social organization of simulated practice.

\subsection{Learner Interactions with Functionally Differentiated Actors in Healthcare Simulation}

Healthcare simulations involve functionally differentiated actors who provide distinct information and situational demands. Patient actors present clinical information and changing conditions for learners to assess and respond to \autocite{de2013simulation}. Peers can contribute professional knowledge and coordinate patient care \autocite{lunde2021exploring}, while embedded healthcare professionals may provide additional information, respond to requests, introduce challenges, or guide the scenario \autocite{nestel2014confederates,koca2023influence}. Family actors (commonly role-played by educators or facilitators) are commonly integrated into the simulations to introduce concerns, emotional responses, and competing situational demands \autocite{kenny2017randomised}, whereas facilitators typically provide cues, guidance, and technical or emotional support \autocite{solli2022alternating}. These functions may be enacted by learners, healthcare professionals, people with lived experience, trained simulated patients, or embedded participants; patient actors may also be represented by manikins or virtual patients \autocite{nestel2014confederates,piispanen2024nursing}. Because these actors provide access to different information, examining how learners distribute their interactions across them can reveal how learners navigate the social organization of simulated practice.

Existing research has begun to examine learners’ interactions with particular actors. Analyses of simulated-patient consultations indicate that simulated patients are active participants whose questions, topic initiations, and delivery of patient information can shape how students organize and advance the consultation \autocite{atkins2019assessing,de2013simulation}. In interprofessional simulations, video-based interaction analysis has traced how students from different professions respond to one another’s actions, share and elaborate professional knowledge, and negotiate a shared treatment plan \autocite{lunde2021exploring}. \textcite{peng2019objective} explicitly distinguished medical students’ communication with a nurse confederate from their communication with a simulated patient, finding that communication patterns directed toward the two actors were differently associated with clinical performance. Based on student interviews, \textcite{piispanen2024nursing} found that nursing students coordinated care with peers, assessed and communicated with virtual patients, interacted with the virtual environment to perform clinical tasks, and sought technical and procedural guidance from facilitators. These studies suggest the relevance of interaction targets to simulation-based learning. However, they have mainly examined learners’ interactions with individual actor types separately and have rarely considered how interactions across multiple actors combine into an overall profile of participation. 

Beyond examining interactions with individual actor types separately, \textit{interaction profiles} are operationalized in this study as recurring patterns in how learners engage across multiple functionally differentiated actors. From a situated learning perspective, these profiles provide a way to describe how learners’ participation is organized through their relationships with functionally differentiated actors \autocite{lave1991situated,o2020situated}. The observed patterns reflect how learners engage with the information, feedback, and participation opportunities available within a particular simulation. Considering the distribution of interactions across actors as a whole can reveal forms of social participation that may be obscured by similar levels of overall interaction \autocite{bergman1997person,tormanen2022person}. Such profiles may be consequential because different actors provide distinct forms of information, expertise, feedback, and participation opportunities; therefore, how learners distribute their interactions across actors may shape the combination of resources available to them. However, limited research has established whether learners form distinct interaction profiles across multiple actors within the same simulation. It also remains unclear whether these profiles are associated with task performance (e.g., whether they differ between higher- and lower-performing groups of learners). Moreover, little is known about how learners with different profiles direct particular communicative behaviors toward different actors.

\subsection{Research Questions}
Previous studies have examined learners’ interactions with particular actors. However, treating each actor type in isolation or aggregating interactions across all actors provides limited insight into learners’ participation in a multi-actor simulation. It remains unclear whether distinct \textit{interaction profiles} emerge in how learners engage with multiple actors within the same simulation.
This motivates the first research question:

\textbf{RQ1: }What distinct learner interaction profiles can be identified based on their interaction patterns with different types of designed actors during the immersive healthcare simulation task? 

Different actors provide access to different information. Variation in how learners engage across actors may be associated with their success in completing the task. The second research question therefore asks:

\textbf{RQ2: }How are different learner interaction profiles associated with task performance?

Interaction profiles indicate how learners distribute their interactions across actors, but they do not explain what learners communicate in those interactions. Examining the communicative behaviors toward interaction targets can clarify how learners with different profiles exchange information and coordinate their actions. The third research question asks:

\textbf{RQ3: }How do learners with different interaction profiles differ in their communicative patterns across interaction targets in the simulation task? 
%------------------------------------------------

\section{Methods}

\subsection{Participants and Learning Context}  \label{sec:paricipants_context}
The present study analyzed data from 212 third-year Bachelor of Nursing students organized into 53 teams who participated in an immersive simulation as part of their regular coursework. The simulation was designed to develop students' clinical assessment, prioritization, teamwork, and communication skills. In each team, two students initially acted as primary nurses, while two additional students later entered the scenario as secondary nurses. One member of the teaching team played the role of a relative, while another played the doctor's role. The simulation lasted approximately 20--30 minutes. 

The scenario involved the management of four patients in a simulated hospital ward. It unfolded across three main phases. First, the two primary nurses received a handover (the briefing) and began assessing and managing the patients (the scenario), one of whom subsequently showed signs of clinical deterioration. Second, the two secondary nurses entered the scenario to provide additional support. Third, following activation of a Medical Emergency Team (MET) call, a doctor entered the scenario to assist with patient management. The simulation ended with a debriefing. 

Students interacted with four main types of actors during the simulation: \textit{peers}, \textit{patients}, a \textit{doctor}, and a \textit{relative}. These actors represented distinct interactional contexts within the task. Peer interactions supported coordination, information sharing, and task allocation within the nursing team. Patient interactions centered on assessment, care, and obtaining or communicating clinically relevant information. Interaction with the doctor provided opportunities for escalation and interprofessional communication. The relative represented an embedded non-clinical actor within the scenario, requiring students to manage communication beyond direct coordination with the healthcare team. Distinguishing these interaction targets was important for the present study because similar communication behaviors may serve different functions depending on whom they are directed toward.

The study protocol was approved by the Monash University Human Research Ethics Committee and was conducted during the second semester of 2023 as part of students' regular simulation-based learning activities. 

\subsection{Data Collection and Preprocessing}
Multimodal data were collected from each simulation. Each participating student wore a wireless lapel microphone to capture individual audio and a positioning sensor that recorded their x--y coordinates and body orientation within the simulated ward. The different data streams were synchronized through a multimodal data capture system \autocite{zhao2022modelling}. The simulation room was also equipped with video cameras, and observers recorded key phases of the scenario to provide contextual information for the captured data.

For the present study, we focused on verbal communication and the interaction target associated with each communication event. Speakers were identified from their respective audio channels, and voice activity detection (VAD) was used to identify speaking intervals. Students' audio recordings were automatically transcribed using OpenAI Whisper. Previous validation of this transcription pipeline reported a weighted average word error rate of 0.089 \autocite{zhao_towards_2024}. The resulting transcripts were segmented into utterances and processed to identify the communication behavior expressed in each utterance. The direction of verbal interaction was inferred from participants' positions and body orientations using socio-spatial formations, including face-to-face and shoulder-to-shoulder configurations \autocite{zhao2022modelling}. Two students met the spatial criteria when they were less than 2 m apart and each was within the other's 180° forward field of view. Prior validation against manual video annotations from 20 simulation sessions showed that 84.7\% of utterances were assigned to the correct conversation \autocite{zhao2024epistemic}. From this, we extracted interaction targets, which were represented according to the actor toward whom the communication was directed: \textit{peer}, \textit{patient}, \textit{doctor}, or \textit{relative}. When an utterance had multiple inferred targets, all were retained, with each initiator-target pair treated separately in the analysis.

\subsection{Communication Coding}

We characterized students' verbal communication using seven behaviors: \textit{task allocation}, \textit{handover}, \textit{escalation}, \textit{call-out}, \textit{questioning}, \textit{responding}, and \textit{acknowledging}. The coding scheme and automated classification pipeline were developed and validated in previous studies \autocite{zhao_towards_2024}.
Thus, we used ConvBERT-based classifiers to automatically code students' communication into the seven communication behaviors as described in \textcite{zhao_towards_2024}. Separate binary classifiers were used for each communication behavior, with the classifiers incorporating preceding sentences as contextual information, and the optimal context size for each behavior determined through five-fold cross-validation \autocite{zhao_towards_2024}. Each coded communication behavior was then associated with the actor toward whom the communication was directed: a \textit{peer}, \textit{patient}, \textit{doctor}, or \textit{relative}. For example, a question directed toward a peer was distinguished from a question directed toward a patient, doctor, or relative. This representation enabled us to analyze not only \textit{what} students communicated, but also \textit{with whom} different forms of communication occurred.

\subsection{Team Task Performance Assessment}

Team task performance was assessed by the lead simulation educator, who was observing the simulation from the technical room, using three criteria aligned with the clinical objectives of the scenario: (1) demonstrating a structured approach to patient assessment and management, (2) recognizing and responding to early signs of patient deterioration, and (3) appropriately activating the Medical Emergency Team (MET) call. Each criterion was rated on a seven-point scale. The scores for the three criteria were averaged to obtain an overall task performance score for each group.

\subsection{Data Analysis}
In this study, we used Heterogeneous Interaction Network Analysis (HINA) to model and analyze the collaborative interaction patterns during the simulation. HINA represents learning processes as networks that distinguish among different types of entities and the relationships among them \autocite{feng2026heterogeneous}. This representation enabled us to examine how students’ interactions with different actors jointly formed broader patterns of participation. HINA provides three-level analysis: 1) meso-level analysis to cluster students based on their interactions with different targets, 2) node-level analysis to characterize the identified clusters, and 3) dyadic-level analysis to examine target-specific communicative patterns within each cluster.

To address \textbf{RQ1}, we first constructed a Student-Target heterogeneous interaction network (HIN) $G_1=\{V_S, V_T, E_1, \omega_1\}$ to model the heterogeneous interactions between students and teacher-designed pedagogical interaction targets during the simulation-based collaborative learning task. In this network, students were represented by one type of node $V_S$, while the interaction targets embedded in the simulation scenario---peer nurses, patients, doctors, and patients’ family relatives---were represented by another type of node $V_T$. Accordingly, $V_T$ consisted of four target-category nodes, whereas $V_S$ consisted of 212 student nodes, with each node representing an individual student. An edge $e_{st}\in E_1$ connecting student $s$ and target $t$ indicated that student $s$ interacted with target  $t$ during the task, while the corresponding edge weight $\omega_{st}$ represented the frequency of such interactions. To identify students who exhibited similar patterns of interaction with the four types of targets, we applied the mesoscale clustering analysis of HINA to the focal student node set $V_S$ in $G_1$. This analysis employs a nonparametric community detection method that automatically infers the number of clusters from the structural patterns in the data, without requiring researchers to prespecify it \autocite{feng2026heterogeneous}. After clustering, each identified cluster was interpreted as a distinct interaction profile.

To further characterize the interaction profile of each identified cluster, we examined two dimensions of each student’s interactions: the overall intensity of their interactions and the breadth of their engagement with different interaction targets. These two dimensions were operationalized using the quantity and diversity metrics provided by HINA’s node-level analysis, respectively. Quantity was calculated as the total frequency of a student’s interactions with the four target types. Diversity measured the variety of these interactions across the target types. A higher diversity value indicated that the student’s interactions were more evenly distributed across the four target types, whereas a lower value indicated that the interactions were concentrated on a smaller subset of targets. Based on assessments of normality and homogeneity of variance, quantity was compared across clusters using a one-way ANOVA, whereas diversity was compared using a Kruskal-Wallis nonparametric test. If the omnibus test indicated a statistically significant difference ($p<.05)$, post hoc pairwise comparisons were conducted using Tukey’s HSD test for quantity and Dunn’s test with Holm correction for diversity.

To understand whether the emergent interaction patterns with the designed targets related to students' assigned group membership, we further tested the association of the identified individual interaction profiles with students’ group membership. We constructed a contingency table cross-tabulating group membership and cluster membership. Given the sparsity of the resulting table and the large number of cells with expected frequencies below five, we applied the Fisher-Freeman-Halton exact test using two-sided Monte Carlo estimation based on 1,000,000 samples with a 99\% confidence interval. A significant association would indicate that the distribution of students’ interaction profiles differed across assigned groups, suggesting that these profiles were related to the group context in which students collaborated.

To address \textbf{RQ2}, groups were classified as higher- or lower-performing using the median task performance score as the cutoff. Students from five groups for which educator assessments were not completed were excluded from analysis. Each student was assigned the task performance category of their group. Students’ interaction profiles identified in RQ1 and performance categories were then cross-tabulated in a contingency table. Based on this, a chi-square test was performed to determine whether the distribution of student interaction profiles differed significantly between the higher- and lower-performing groups. To account for within-group dependence, we additionally conducted a permutation test by randomly shuffling performance category labels across groups 10,000 times, keeping group membership and students’ interaction profiles fixed and using the chi-square statistic as the test statistic.

To address \textbf{RQ3}, we examined what students communicated to different interaction targets within each identified profile. For each interaction profile cluster $k$, we constructed a Target-Communication behavior HIN, denoted as $G_2^{(k)}=(V_T,V_C,E_2^{(k)}, \omega_2^{(k)})$. The two node sets represented the interaction targets ($V_T$) and the coded communication behaviors ($V_C$), respectively. An edge indicated that students exhibited a particular communication behavior when interacting with a given target, while its weight represented the frequency of this occurrence within the cluster. Because the four interaction targets varied in their overall interaction frequencies, we applied HINA’s dyadic-level pruning with the degrees of the interaction target nodes $V_T$ in $G_2^{(k)}$ fixed to control for the interaction intensity of each target. Only edges that occurred significantly more frequently than expected under the corresponding null model were retained ($\alpha=.05$) \autocite{feng2026heterogeneous}. The HINA dyadic-level analysis produced a pruned HIN for each profile, retaining only the behavior and target associations that were stronger than chance. Pruning matters here because raw interaction counts are dominated by frequent but unremarkable exchanges, so filtering to the statistically prominent links exposes what each profile treated as its priority. The surviving associations therefore act as a signature of each cluster's communication patterns. They show not only whom students engaged, but which kinds of communication defined those engagements, and this further allows us to compare the three profiles based on their communication process characteristics. All HINA analyses were conducted using the HINA web tool (\url{hina-network.com}) and Python package (v0.7.6).

\section{Results}
\subsection{RQ1: Three Interaction Profiles Based on Interaction Targets}
\begin{figure}[ht]\centering
\includegraphics[width=\linewidth]{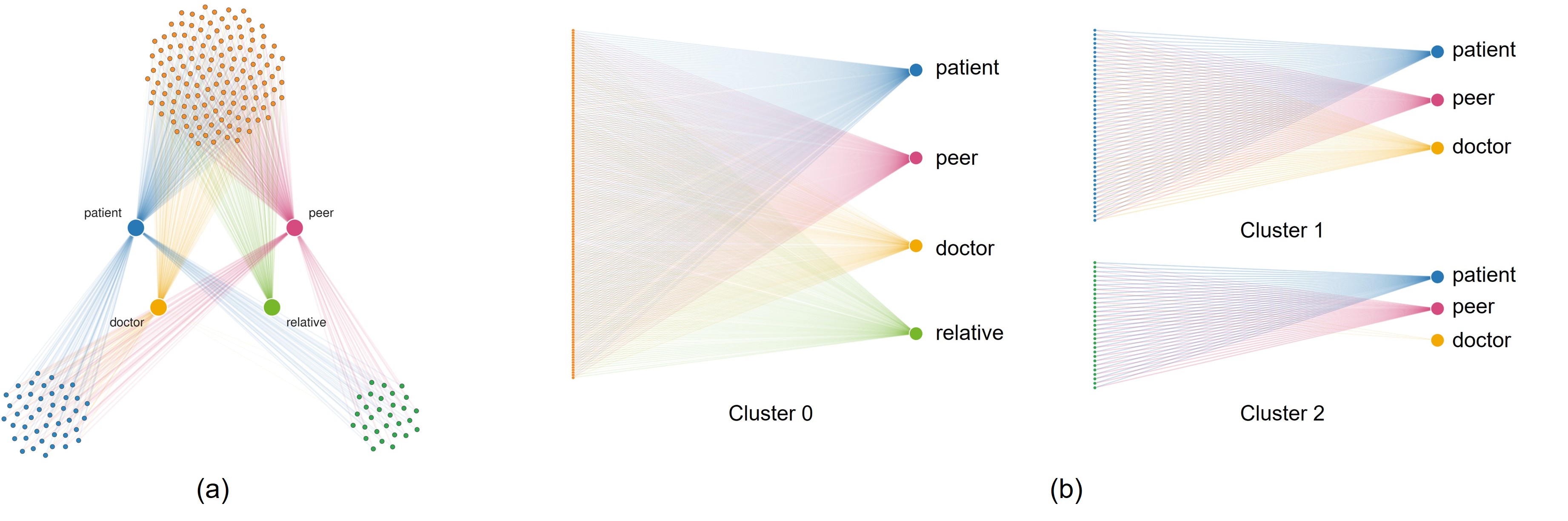}
\caption{(a) Three interaction profiles identified through HINA mesoscale clustering. (b) Profile-specific student–target HINs. Small orange, blue, and green nodes (around the periphery in (a) and on the left in (b)) represent students in the three profiles. Larger nodes (in the center in (a) and on the right in (b)) represent interaction target types.}
\label{fig:clustering overview}
\end{figure}

After conducting mesoscale clustering analysis, we identified three distinct interaction profiles based on whom students interacted with. Figure~\ref{fig:clustering overview}(a) shows an overview of the clustering results, with student nodes colored according to their assigned interaction profiles. To illustrate these profiles, we visualized the Student–Target HIN for each cluster, as shown in Figure~\ref{fig:clustering overview}(b). 

\begin{itemize}[noitemsep] % [noitemsep] removes whitespace between the items for a compact look
\item \textbf{Cluster 0}: \textbf{Distributed Interaction Profile} (n=139). Students in Cluster 0 interacted extensively with all four types of targets, including patients, peers, doctors, and relatives. Compared with the other two clusters, their interactions were distributed across a broader range of targets, with no target type being largely excluded from their interaction networks.

\item \textbf{Cluster 1}: \textbf{Clinical-Focused Interaction Profile} (n=44). Students in Cluster 1 primarily interacted with patients, peers, and doctors, while showing no interaction with relatives. Their interactions therefore concentrated on actors who were directly involved in clinical care and teamwork.

\item \textbf{Cluster 2}: \textbf{Narrowly Focused Interaction Profile} (n=29). Students in Cluster 2 demonstrated predominant interactions with patients and peers, but very limited interactions with doctors and relatives. This profile thus reflected a narrow interaction scope, largely confined to patients and peers.
\end{itemize}

\begin{figure}[ht]\centering
\includegraphics[width=0.7\linewidth]{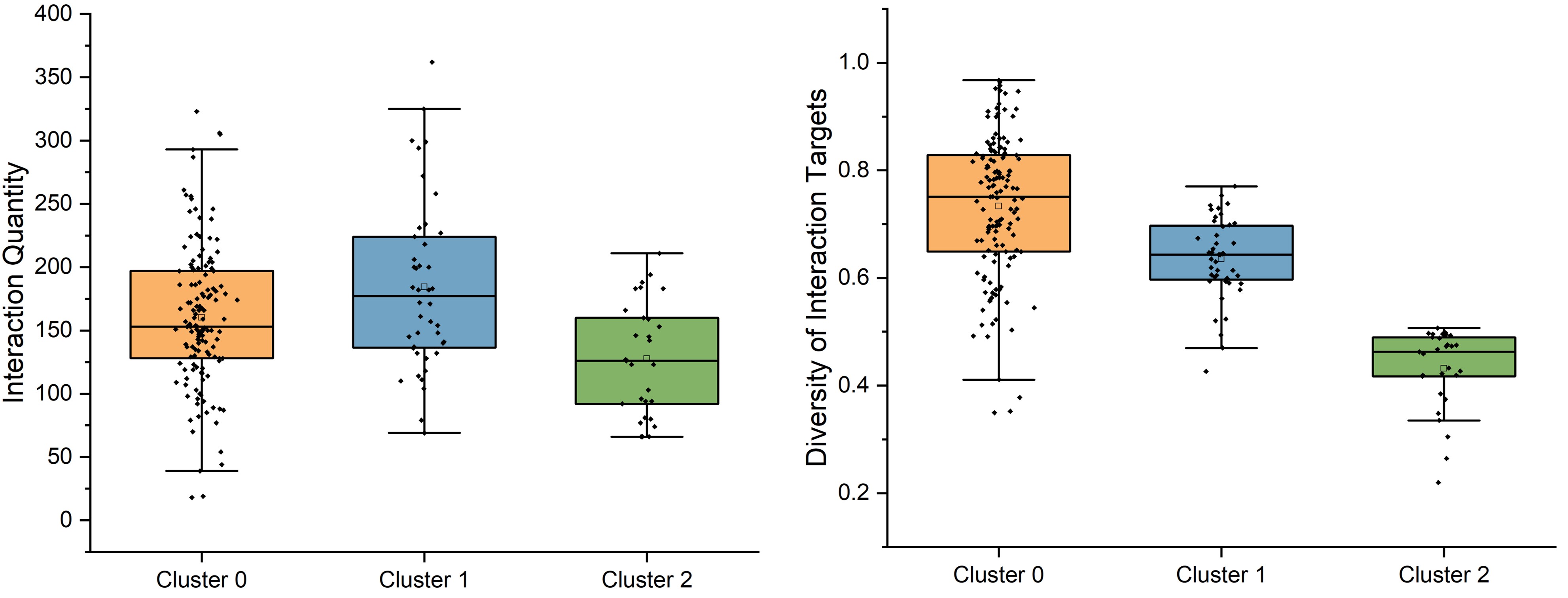}
\caption{Interaction quantity and interaction target diversity of three interaction profiles}
\label{fig:quantity and diversity}
\end{figure}

To further quantify these differences, we calculated the overall interaction quantity and diversity of interaction targets for each student and compared them across the three clusters. Figure~\ref{fig:quantity and diversity} presents the distributions of these two metrics across the three interaction profiles. A one-way ANOVA revealed a significant difference in interaction quantity among the clusters ($F(2,209)=8.69$, $p<.001$). Tukey HSD post hoc comparisons showed significant differences between all pairs of clusters (see Table~\ref{tab:quantity_posthoc}), with Cluster 1 exhibiting the highest interaction quantity, followed by Cluster 0 and Cluster 2. A Kruskal-Wallis test also revealed a significant difference in diversity of interaction targets among the three clusters ($H(2)=85.13$, $p<.001$). Post hoc comparisons using Dunn's test with Holm-adjusted $p$-values revealed significant differences between all pairs of clusters (see Table~\ref{tab:diversity_posthoc}). Cluster 0 exhibited the highest interaction target diversity, followed by Cluster 1 and Cluster 2. This ordering closely mirrored the target compositions shown in Figure~\ref{fig:clustering overview}(b), supporting the progressively narrower distribution of interaction targets across the Distributed, Clinical-Focused, and Narrowly Focused profiles.

\begin{table}[hbtp]
\caption{Tukey HSD pairwise comparisons of interaction quantity across interaction profiles}
\centering
\label{tab:quantity_posthoc}
\begin{tabular}{lccc}
\toprule
Comparison & Mean difference & 95\% CI & Adjusted $p$ \\
\midrule
Cluster 1 vs. Cluster 0 & $24.08$ & $[0.83,\ 47.32]$ & $.040$ \\
Cluster 0 vs. Cluster 2 & $32.63$ & $[5.20,\ 60.06]$ & $.015$ \\
Cluster 1 vs. Cluster 2 & $56.71$ & $[24.57,\ 88.85]$ & $<.001$ \\
\bottomrule
\end{tabular}

\vspace{2pt}
{\footnotesize
\textit{Note}. Mean differences were calculated as the mean of the first cluster minus that of the second cluster.
}

\end{table}

\begin{table}[!hbtp]
\centering
\caption{Holm-adjusted Dunn’s post hoc comparisons of interaction target diversity across interaction profiles}
\label{tab:diversity_posthoc}

\begin{tabular}{lccc}
\toprule
Comparison & Mean-rank difference & $|z|$ & Adjusted $p$ \\
\midrule
Cluster 0 vs. Cluster 1 & $45.43$  & $4.28$ & $<.001$ \\
Cluster 0 vs. Cluster 2 & $111.13$ & $8.87$ & $<.001$ \\
Cluster 1 vs. Cluster 2 & $65.70$  & $4.48$ & $<.001$ \\
\bottomrule
\end{tabular}

\vspace{2pt}
{\footnotesize
\textit{Note}. Positive mean-rank differences indicate that the first cluster had a higher mean rank than the second. 
}
\end{table}

Because interaction profiles were derived from their engagement with the four types of pedagogically designed actors, we further examined whether students' process-informed cluster membership was associated with their original group membership. A Monte Carlo Fisher-Freeman-Halton test using 1,000,000 samples revealed a significant association between the two variables ($p<.001$). This analysis indicated that students did not develop their interaction profiles independently, but that members of the same group tended to fall into the same profile. To describe this association, we summarized the distribution of interaction profile compositions within groups, as shown in Table~\ref{tab:team_composition}. Profile compositions indicate the numbers of students belonging to different interaction profiles, arranged in descending order irrespective of profile identity. Among the 53 groups, 27 (50.94\%, more than half) were homogeneous, with all four students belonging to the same interaction profile. A further 13 groups (24.53\%) exhibited a 3--1--0 composition, meaning that three of the four members shared the same interaction profile, whereas the remaining groups showed more heterogeneous compositions. Overall, 40 of the 53 groups (75.47\%) had at least three members belonging to the same interaction profile. These findings suggest a tendency for members of the same group to develop the same interaction profile, indicating that students' choices of whom to interact with may have been shaped partly by group-level interaction dynamics.

\begin{table}[!hbtp]
\centering
\caption{Distribution of interaction-profile compositions within groups}
\label{tab:team_composition}

\begin{tabular}{ccc}
\toprule
 Profile composition & Number of groups & Proportion \\
\midrule

     4--0--0 & 27 & 50.94\% \\
     3--1--0 & 13 & 24.53\% \\
     2--2--0 & 6  & 11.32\% \\
     2--1--1 & 7  & 13.21\% \\
    Total & 53 & --- \\
\bottomrule
\end{tabular}
\end{table}

%------------------------------------------------
\subsection{RQ2: Association Between Interaction Profiles and Task Performance}
We next examined whether students’ interaction profiles were associated with task performance. A chi-square test indicated that the distribution of interaction profiles differed significantly between students from higher- and lower-performing groups ($\chi^2(2)=6.71$, $p=.035$).  However, this association was not statistically significant in the group-level permutation test accounting for within-group dependence ($p=.232$).

Table~\ref{tab:contingency_table} presents the contingency table of interaction profiles by performance group, showing the number and proportion of students from higher- and lower-performing groups within each interaction profile. These results indicated that the \textit{Clinical-Focused Interaction Profile} (Cluster 1) contained the highest proportion of students from higher-performing groups (46.51\%), followed by the \textit{Distributed Interaction Profile} (Cluster 0, 39.17\%). In contrast, only 17.24\% of students in the \textit{Narrowly Focused Interaction Profile} (Cluster 2) were from higher-performing groups, whereas 82.76\% were from lower-performing groups. Notably, this pattern paralleled the earlier findings for interaction quantity in RQ1. The \textit{Clinical-Focused Interaction Profile} (Cluster 1) was characterized by the highest interaction quantity and contained the largest proportion of students in higher-performing groups, whereas the \textit{Narrowly Focused Interaction Profile} (Cluster 2) showed the lowest interaction quantity and the smallest proportion from higher-performing groups.

\begin{table}[hbtp]
\caption{Distribution of students in higher- and lower-performing groups across interaction profiles. Students from five groups with missing performance scores were excluded.}
\centering
\label{tab:contingency_table}
\begin{tabular}{lccc}
\toprule
& \multicolumn{2}{c}{Task Performance} & \\
\cmidrule(lr){2-3}
Interaction Profile & High, $n$ (\%) & Low, $n$ (\%)  \\
\midrule
Cluster 0: Distributed Interaction Profile & $47 (39.17\%)$ & $73 (60.83\%)$  \\
Cluster 1: Clinical-Focused Interaction Profile& $20 (46.51\%) $ & $23 (53.49\%)$  \\
Cluster 2: Narrowly Focused Interaction Profile & $5 (17.24\%) $ & $24 (82.76\%)$ \\
\bottomrule
\end{tabular}
\end{table}

\subsection{RQ3: Difference in Communicative Patterns Across Interaction Targets}

\begin{figure}[ht]\centering % Using \begin{figure*} makes the figure take up the entire width of the page
\includegraphics[width=0.9\linewidth]{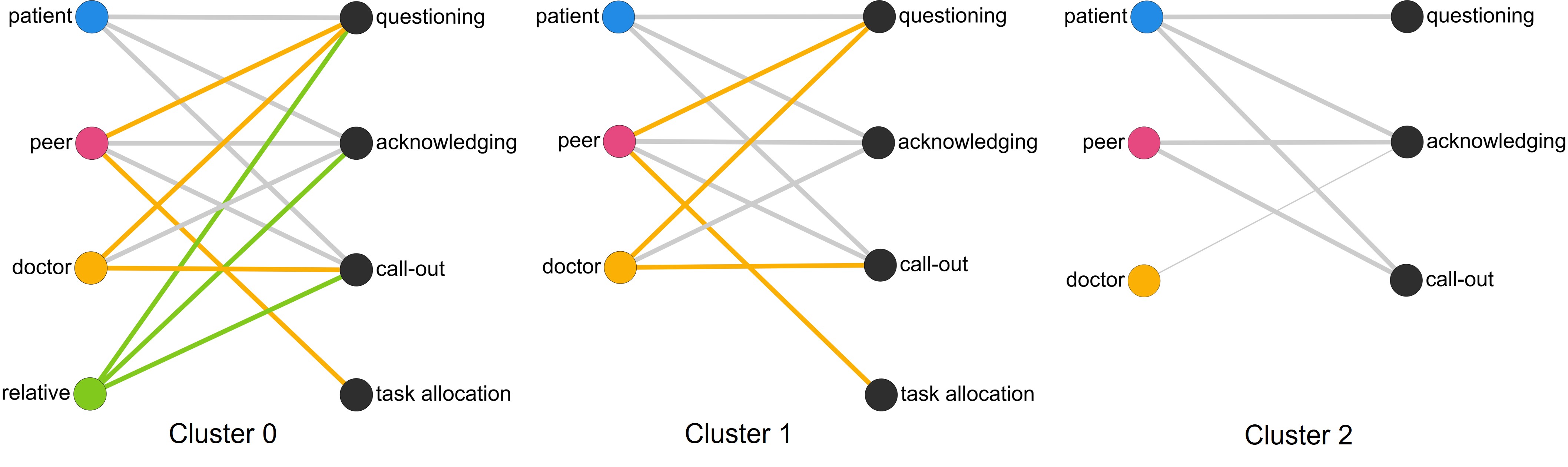}
\caption{Pruned Target-Communication HINs for three interaction profiles}
\label{fig:dyadic pattern}
\end{figure}

The pruned Target-Communication HINs for the three interaction profiles are presented in Figure~\ref{fig:dyadic pattern}. 
Although included in the analysis, \textit{handover} and \textit{escalation} are not displayed because none of their associations with interaction targets met the significance criterion after pruning.
Across all three profiles, students showed prominent \textit{questioning}, \textit{acknowledging}, and \textit{call-out} behaviors when interacting with patients. This common pattern suggests that patient interaction served as a central communicative anchor across the profiles, with students consistently engaging in information seeking and elaboration around patient care.

Beyond this shared pattern, the three profiles showed different sets of statistically prominent connections. 
As described in Section~\ref{sec:paricipants_context}, students worked with peer nurses to care for the patient, while the doctor provided opportunities for interprofessional communication. The relative, by contrast, was deliberately included to introduce disruptions peripheral to the immediate clinical demands of the task. Compared with the other two profiles, the \textit{Narrowly Focused Interaction Profile} (Cluster 2) exhibited a relatively restricted communicative pattern. Although students acknowledged and called out information to peers, peer questioning and task allocation were not retained as statistically prominent connections, suggesting that these forms of peer coordination were less characteristic of this profile. Moreover, questioning and call-outs directed toward doctors were not significant, suggesting limited professional consultation and information sharing with experts.  
The patterns suggest that peer coordination and interprofessional communication with doctors were less characteristic of this profile.

By contrast, the \textit{Clinical-Focused Interaction Profile} (Cluster 1) showed prominent communication with peers and doctors, with significant associations of peer-questioning, peer-task allocation, doctor-questioning, and doctor-call-out. These behaviors reflect a more coordinated communicative pattern in which students used peer communication to coordinate group work and doctor communication to seek or communicate professional input. 

The \textit{Distributed Interaction Profile} (Cluster 0) displayed similarly prominent peer questioning, peer task allocation, and information exchange with doctors. However, it also showed prominent questioning, acknowledging, and call-out behaviors involving relatives. This pattern suggests that although students in this profile may have engaged in a broad range of communicative behaviors, their communication also extended to the relative, reflecting broader engagement with the competing demands embedded in the scenario. 

\section{Discussion}

\subsection{Collaborative Interaction Patterns in Multi-Actor Simulation}

By considering students’ interaction targets and their target-specific communicative behaviors, this study examined students' collaborative interaction patterns in multi-actor simulation. The results revealed three interaction profiles: \textit{Distributed}, \textit{Clinical-Focused}, and \textit{Narrowly Focused Interaction Profile}. These profiles differed in how students distributed their interactions across different targets, in overall engagement, and in their associations with task performance and communicative patterns. Notably, the findings showed that interaction quantity and diversity of interaction targets did not correspond to task performance in the same way. These two metrics represent two complementary aspects of students’ collaborative participation \autocite{feng2025analyzing}, which may together offer a useful perspective for future research. Descriptively, greater interaction quantity coincided with a higher representation of learners from high-performing groups.
One possible reason is that overall interaction quantity may reflect students’ basic level of engagement in the collaborative task \autocite{reeve2025specialized}, and more intensive interaction may provide students with more opportunities to obtain and share task-relevant information and coordinate their actions with others. This finding echoes previous research linking more frequent interaction to greater engagement and stronger learning outcomes \autocite{mesmer2009information, yoo2014can, zhao2024team, qianru2022interaction}. However, the same pattern was not observed for the diversity of interaction targets. Although the \textit{Distributed Interaction Profile} exhibited the greatest diversity, it did not have the highest proportion of students in the higher-performing groups. In other words, interacting with a wider range of actors may not be able to support more effective collaboration. This may be because students in this cluster extended their communication to relatives, which was less directly connected to the central clinical task and, in fact, were intended to play a distracting role. This finding is particularly important because, as in real-world practice, learners may encounter multiple interaction targets whose requests and contributions are not always aligned with immediate priorities, making it necessary to judge which interactions to prioritize \autocite{sorensen2014interruptions, abdelhadi2022work}, which was a key part of the learning design intent in our study's context. Therefore, the importance of directing communication toward appropriate actors relevant to current task demands is highlighted. This raises an important consideration for simulation-based learning environment design: rather than creating artificially simplified environments, simulation could deliberately incorporate actors with varying relevance to the task, providing opportunities for students to practice deciding whom to engage with and for what purpose.

Through a closer examination of target-specific communicative patterns, we found that the limitation of the \textit{Narrowly Focused Interaction Profiles} was not only that students interacted less, but also that their existing interactions mainly involved basic information exchange, with fewer key communications, such as task allocation and questioning. By contrast, the \textit{Clinical-Focused Interaction Profile} was characterized by prominent peer coordination and communication with the doctor. 
Consistent with previous research emphasizing the importance of within-group coordination and interprofessional communication \autocite{zhou2025determining}, these findings suggest that productive collaboration may involve coordinating work within the group while also seeking expertise from relevant professionals beyond the group. From a situated learning perspective, the interaction profiles represent different ways in which students participate in clinical practice through engagement with functionally distinct actors. These profiles capture how participation is organized across social relations that offer different opportunities to coordinate teamwork and engage with role-specific knowledge.

These findings also have practical implications for assessing and supporting collaboration in simulation-based learning. Alongside overall interaction intensity, assessment could consider students’ communicative behaviors at a fine-grained level, such as whether students’ interactions during the simulation are overly concentrated or dispersed, potentially limiting access to relevant input or diverting attention from task priorities. This perspective could inform the design of scaffolding, for example, by distinguishing students who need encouragement to engage from those who need support to make their participation purposeful.

\subsection{Capturing Interactions with Different Types of Actors Using HINA}

This study used HINA as the primary modelling and analytical approach. At the conceptual level, a key advantage is that HINA does not treat all interlocutors as a homogeneous category of entities. This perspective allows learners’ relationships with different actor types to be explicitly distinguished and modelled. However, previous learning analytics methods, such as Social Network Analysis \autocite{wasserman1994social, marin2011social}---an approach widely used in research on group collaboration---can obscure these distinctions when different entity types are represented as homogeneous nodes \autocite{dado2017review}. For example, students and teachers have been represented within a single node set despite their different pedagogical roles \autocite{lopez2022analysis, saqr2018social}. In such representations, differences between actor types are not explicitly reflected in the network structure. 

At the methodological level, HINA explicitly incorporates differences between entity types into network modelling, allowing us to represent interaction initiators and interaction target types as two distinct node sets. Beyond the issue of participant differentiation, previous networks representing only connections between participants do not capture discussion content and therefore offer limited insight into what is communicated and how information is exchanged through collaboration \autocite{oshima2012knowledge}. HINA can incorporate communicative behaviors as a type of node set to examine coded communication content and forms, as illustrated by previous studies linking students and participation behaviors \autocite{su2026comparing, wu2026exploring}. Furthermore, HINA’s three-level analytical framework connects individual interaction characteristics, shared interaction patterns, and statistical testing of specific communicative relationships, enabling us to capture how students’ interactions are organized.

\subsection{Limitations and Future Directions}

This study has several limitations. \textit{First}, this study examined verbal communication as a major form of students’ interactions, but other forms of interaction were not included in the analysis. Future studies are encouraged to incorporate multimodal data, such as gaze, gestures, and physical actions, to enrich the understanding of collaborative interaction. \textit{Second}, although we used a comprehensive framework provided by HINA to analyze students' interactions in a fine-grained way, the current analysis did not explore temporal patterns in students’ interactions with different targets. Future research could apply HINA to different task phases or integrate other temporal analysis methods to examine how these interaction patterns evolve over time.
\textit{Third}, the staged scenario afforded unequal interaction opportunities. Primary nurses participated from the beginning and secondary nurses joined later. Thus, interaction patterns may partly reflect learner roles, exposure time, and task progression. Although inherent to the authentic design, these dependencies limit causal interpretation. Future studies can compare interaction rates per active minute and examine target-specific patterns across phases, roles, and actor availability.
\textit{Fourth}, the dyadic pruning analysis identifies prominent target-communication associations within each profile, and differences across profiles were compared descriptively rather than tested statistically. Future research could test such differences on the unpruned edge weights before pruning. 
\textit{Fifth}, performance was assessed at the team level by a single educator and dichotomised for the exploratory comparison. Although this reflected the authentic assessment practice, it reduced sensitivity and limited the robustness of profile--performance conclusions. Future studies can include continuous scores, incorporate multiple raters if feasible (e.g., under more controlled conditions) and examine these relationships using team-level or multilevel analyses.
\textit{Finally}, this study examined one nursing cohort and one simulation scenario, limiting the generalizability of the identified profiles. Future studies should examine whether they emerge across different scenarios, actor configurations, and professional contexts.

\section{Conclusion}
This study examined how learners participate in a collaborative task in a multi-actor simulation-based learning environment. We identified and characterized three distinct emergent interaction profiles based on whom they communicated with. The findings highlight that understanding collaboration requires looking beyond how much learners interact to consider how they direct their communication toward different actors. The findings suggest that interaction breadth alone does not fully characterize collaborative participation; examining whom learners engage with and how they communicate provides a more differentiated account of their participation. 
Future research is encouraged to build on these insights to develop adaptive support that responds to learners’ emerging interaction patterns, helping them make their participation more purposeful as task demands evolve.

%------------------------------------------------
%\phantomsection
%\section*{Acknowledgments} % The \section*{} command stops section numbering
%\addcontentsline{toc}{section}{Acknowledgments} % Adds this section to the table of contents

%Blind for review. 

%\section*{Declaration of Conflicting Interest} % The \section*{} command stops section numbering

%\addcontentsline{toc}{section}{Declaration of Conflicting Interest} % Adds this section to the table of contents

% The author(s) declared no potential conflicts of interest with respect to the research, authorship, and/or publication of this article.

%Blind for review.

%\section*{Funding} % The \section*{} command stops section numbering

%\addcontentsline{toc}{section}{Funding} % Adds this section to the table of contents

% This study was financially supported by Company X.
%Blind for review.

%----------------------------------------------------------------------------------------
%	REFERENCE LIST
%----------------------------------------------------------------------------------------
\phantomsection

\printbibliography 

%----------------------------------------------------------------------------------------

\end{document}